\documentclass[aps,pra,twocolumn,10pt,showpacs,superscriptaddress,floatfix,nofootinbib]{revtex4-2}
\usepackage[utf8]{inputenc}
\usepackage[T1]{fontenc}
\usepackage[english]{babel}
\usepackage{amsmath,amssymb,mathtools}
\usepackage{xcolor}
\usepackage{graphicx}
\usepackage{booktabs}
\usepackage{array}
\usepackage[skip=3pt plus 1pt]{parskip}
\usepackage[hidelinks]{hyperref}
\graphicspath{{figures/}}

\hypersetup{
  pdftitle={A Hybrid Quantum-Classical Method Based on a Higher-Order Ising Model for Finding Lattice Configurations Without Axis-Aligned Squares or Cubes},
  pdfauthor={Sergey R. Usmanov, Alexander M. Semenov, Gleb V. Salakhov, Aleksey K. Fedorov}
}

\begin{document}

\title{A hybrid quantum-classical method based on a higher-order Ising model\texorpdfstring{\\}{ }
for finding lattice configurations without axis-aligned squares or cubes}

\author{Sergey~R.~Usmanov}
\email{s.usmanov@qboard.tech}
\affiliation{Cloud Quantum Technologies, Moscow 121205, Russia}

\author{Alexander~M.~Semenov}
\affiliation{Cloud Quantum Technologies, Moscow 121205, Russia}

\author{Gleb~V.~Salakhov}
\affiliation{Russian Quantum Center, Skolkovo, Moscow 121205, Russia}
\affiliation{Moscow Institute of Physics and Technology (National Research University), Dolgoprudny, Moscow Region 141701, Russia}

\author{Aleksey~K.~Fedorov}
\affiliation{Russian Quantum Center, Skolkovo, Moscow 121205, Russia}
\affiliation{Gazprombank, Moscow 117420, Russia}

\begin{abstract}
We study the combinatorial problem of marking the maximum number of sites on a square or cubic integer lattice without marking all vertices of any axis-aligned square or cube.
In spin variables, these geometric constraints map directly to an Ising Hamiltonian with fourth- and eighth-order many-body interactions.
To search for dense feasible configurations without introducing auxiliary spins, we combine continuous spin-amplitude dynamics driven by a normalized sign-gradient Ising annealer (NSGIA) with local search over feasible configurations.
For square lattices of side lengths $n = 25, 29, 31$, and $32$, the method yields lower bounds of $315, 409, 461$, and $489$ marked sites, improving on the previously published values by $1, 1, 5$, and $3$ sites, respectively.
Verified feasible configurations are constructed up to $1051$ sites on a $50\times 50$ lattice and $6066$ sites on a $20\times 20\times 20$ lattice.
Across fixed-parameter benchmarks, local search improves on the NSGIA output in $171$ out of $210$ runs, adding $16.5$ sites on average on square lattices and $33.2$ sites on cubic lattices.
\end{abstract}

\maketitle

\section{Problem Statement and Spin Model}

\begin{figure}[t]
\centering
\includegraphics[width=\linewidth]{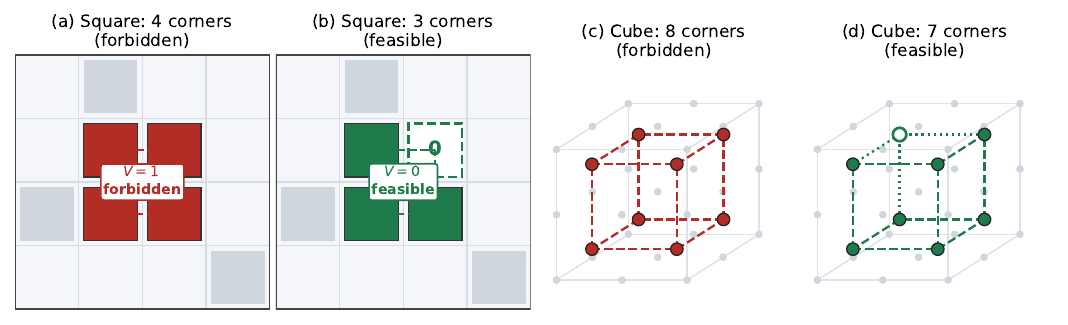}
\caption{Marked sites at the vertices of an axis-aligned square (a, b) and cube (c, d). In panels (a) and (c), all vertices of the figure are marked, producing a constraint violation ($V=1$); in panels (b) and (d), one vertex remains unmarked ($V=0$).}
\label{fig:concept}
\end{figure}

Consider a $D$-dimensional integer lattice $\Lambda_n = \{0,\ldots,n-1\}^D$ with $n$ sites along each axis.
The objective is to mark the maximum number of sites, denoted $a_D(n)$, such that no axis-aligned square in two dimensions ($D=2$) has all four vertices marked, and no axis-aligned cube in three dimensions ($D=3$) has all eight vertices marked (Fig.~\ref{fig:concept}).
This exclusion holds across all side lengths $d \in \{1,\ldots,n-1\}$.
In the On-Line Encyclopedia of Integer Sequences (OEIS), the resulting sequences correspond to entries A227133 ($D=2$) and A268239 ($D=3$)~\cite{oeis_sq,oeis_cb}.

In the language of many-body physics, both problems define Ising-type lattice models with long-range multi-spin couplings.
Unlike topological quantum error-correcting codes, where multi-body operators act on local plaquettes of neighboring sites~\cite{kitaev}, each site here participates in squares or cubes of every scale $d$, directly coupling distant spins across the lattice.
Applied interest in higher-order spin Hamiltonians stems from wavelength assignment in optical networks~\cite{boev_wa} and the development of hardware and optoelectronic higher-order Ising machines~\cite{ma2026,bashar2023,deprins2026}.
Related group-exclusion constraints also appear in nuclear in-core fuel management~\cite{usmanov_fuel}, vehicle routing~\cite{feld}, job-shop scheduling~\cite{kurowski}, and bin packing~\cite{bozhedarov}.

The planar problem was studied by Ajtai and Szemer\'edi~\cite{ajtai}, and the multidimensional Szemer\'edi theorem of Furstenberg and Katznelson~\cite{fk} implies that the asymptotic density of marked sites vanishes as $n \to \infty$: $a_D(n)/n^D \to 0$.
In other words, any fixed positive density on a sufficiently large lattice inevitably contains a fully marked axis-aligned square or cube.
Because exact values of $a_D(n)$ are known only for small $n$, every explicitly constructed feasible configuration of $m$ sites establishes a constructive lower bound $a_D(n) \ge m$.
In this work, we tighten these bounds and analyze how spin-dynamics simulation and local search interact when combined into a single solver.

Let $\mathcal{F}_n^{(D)}$ denote the set of all axis-aligned squares for $D=2$ and cubes for $D=3$.
Since a figure of side length $d$ admits $(n-d)^D$ placements in $\Lambda_n$, the total number of constraints is
\begin{align}
\bigl|\mathcal{F}_n^{(2)}\bigr| &= \sum_{d=1}^{n-1}(n-d)^2 = \frac{n(n-1)(2n-1)}{6}, \nonumber\\
\bigl|\mathcal{F}_n^{(3)}\bigr| &= \sum_{d=1}^{n-1}(n-d)^3 = \left(\frac{n(n-1)}{2}\right)^2 .
\label{eq:counts}
\end{align}
On a $50^2$ lattice ($2500$ sites), Eq.~\eqref{eq:counts} yields $40\,425$ four-body constraints; on a $20^3$ lattice ($8000$ sites), it yields $36\,100$ eight-body constraints.

Assign a binary variable $x_v \in \{0,1\}$ to each site $v \in \Lambda_n$, with $x_v = 1$ for a marked site and $x_v = 0$ for an unmarked site.
The monomial $\prod_{v \in F} x_v$ equals $1$ if and only if all vertices of $F$ are marked.
Giving unit reward to each marked site produces the cost Hamiltonian
\begin{equation}
H_c(\mathbf{x}) = -\sum_{v \in \Lambda_n} x_v + c \sum_{F \in \mathcal{F}_n^{(D)}} \prod_{v \in F} x_v = -m + c V(\mathbf{x}),
\label{eq:energy}
\end{equation}
where $V(\mathbf{x})$ counts the violated figures and $c > 0$ is the penalty weight.
Unmarking one vertex of a violated figure increases the first term by $1$ and lowers the second term by at least $c$.
For $c > 1$, the energy strictly decreases, so every ground state of $H_c$ is feasible ($V = 0$) and maximizes $m$.
In our numerical runs, values $c \le 1$ were also permitted during search, so feasibility was verified directly rather than inferred from energy alone.

Under the spin mapping $s_v = 2x_v - 1 \in \{-1, +1\}$, minimizing Eq.~\eqref{eq:energy} becomes a spin-Hamiltonian ground-state problem~\cite{lucas}.
Reducing Eq.~\eqref{eq:energy} to pairwise couplings in quadratic unconstrained binary optimization (QUBO) form requires a large number of auxiliary spins~\cite{semenov2025}.
Working directly with the polynomial~\eqref{eq:energy} as a higher-order unconstrained binary optimization (HUBO) model preserves the original $N = n^D$ spins along with native fourth- and eighth-order couplings; direct higher-order formulations are actively pursued in both classical~\cite{bybee} and quantum optimization algorithms~\cite{kiktenko2026}.

\section{Hybrid Quantum-Classical Method}

\subsection{Stage 1: Spin-amplitude dynamics}

In a coherent Ising machine, spin orientations are encoded in optical field phases differing by $\pi$~\cite{inagaki,mcmahon2016,mohseni2022}, while in its numerical models and related dynamical solvers they are represented by the signs of continuous amplitudes~\cite{simcim,goto2021}.
The same representation underlies the classical Normalized Sign-Gradient Ising Annealer (NSGIA)~\cite{nsgia}.

Each lattice site is assigned a continuous amplitude $a_v \in [-1, 1]$, substituted into Eq.~\eqref{eq:energy} via $x_v = (1 + a_v)/2$.
With all other amplitudes held fixed, $H_c$ is linear in $a_v$, and its partial derivative takes the form
\begin{equation}
\frac{\partial H_c}{\partial a_v} = \frac{1}{2} \left( -1 + c \sum_{F \ni v} \prod_{u \in F \setminus \{v\}} \frac{1 + a_u}{2} \right).
\label{eq:field}
\end{equation}
A negative derivative favors increasing $a_v$, whereas a positive derivative favors decreasing it.
Let $\mathbf{g}_t$ be the normalized sign vector of the gradient in Eq.~\eqref{eq:field}.
The momentum update with step vector $\mathbf{p}_t$ reads
\begin{align}
\mathbf{p}_{t+1} &= \alpha \mathbf{p}_t + (1 - \alpha)\,\delta_t (\mathbf{r}_t - \mathbf{g}_t), \nonumber\\
\mathbf{a}_{t+1} &= \Pi_{[-1,1]}(\mathbf{a}_t + \mathbf{p}_{t+1}),
\label{eq:update}
\end{align}
where $\alpha$ is the inertia parameter, $\Pi_{[-1,1]}$ clips each component to $[-1, 1]$, and the step scale $\delta_t = \Delta t \sqrt{N}\,(1 - t/T)$ decays linearly over $T$ iterations.
The random direction $\mathbf{r}_t$ is formed by projecting a Gaussian random vector onto the subspace orthogonal to $\mathbf{a}_t$, scaling its Euclidean norm to $\sigma \sqrt{N}$, taking a random linear combination with $-\mathbf{a}_t$ using independent weights drawn uniformly from $[0, 1)$, and normalizing the sum (zero vectors are left unchanged).
Initial amplitudes are set to $\pm 10^{-4}$ with equal probability and $\mathbf{p}_0 = \mathbf{0}$, following Algorithm~4 of Ref.~\cite{nsgia}.
At every iteration, sites with $a_v \ge 0$ are read out as marked, and the densest feasible configuration encountered is recorded without feeding back into the spin dynamics.

\subsection{Stage 2: Local search and independent verification}

Configurations returned by Stage~1 are often locally maximal: no free site can be marked without creating a forbidden figure.
To move beyond these local optima, Stage~2 supplements random feasible additions with local replacement moves.
Once no feasible addition remains, the search prioritizes unmarked sites that close the fewest forbidden figures and, before marking such a site, unmarks one of the remaining vertices in each of those figures.
Recently modified sites are placed on a short tabu list to prevent immediate cycling, and the search periodically restarts from the best configuration found so far.
Both the marked-site count and the absence of forbidden squares or cubes across all scales $1 \le d < n$ are verified by an independent checker.

All computations were performed on an Intel Core Ultra~7 255H processor (32~GiB RAM).
In the first series of runs, previously selected instances with individually tuned parameters were reproduced with step-by-step verification of every site before and after local search (for square lattices at $n=30$ and $32$, two rounding modes of the C++ NSGIA implementation were tested).
In the second, fixed-parameter series, three independent single-core runs were executed for each lattice size $n$: two NSGIA trajectories of $4000$ steps each were run, the densest feasible configuration was selected, and local search was applied for up to $10.5 \times 10^6$ moves.
The fixed parameters $(\Delta t, \sigma, \alpha, c)$ were $(1, 2, 0.5, 1)$ for square lattices and $(1.5, 2, 0.35, 1.015625)$ for cubic lattices.

\section{Numerical Results}

\subsection{Square lattices (\texorpdfstring{$n \le 50$}{n <= 50})}

In the first series, all known exact values of $a_2(n)$ for $n \le 13$~\cite{oeis_sq} were reproduced.
Over the range $14 \le n \le 32$, results were benchmarked against the bounds listed in OEIS A227133 as of September 4, 2026: the hybrid solver matched the published values at $15$ sizes and improved upon them at four sizes (Table~\ref{tab:square}).
Verified feasible configurations were also constructed for every $n$ from $33$ to $50$, reaching $1051$ marked sites at $n = 50$.

\begin{table}[t]
\centering
\caption{Number of marked sites on square lattices for selected sizes in the first series of runs: published OEIS A227133 baseline, maximum reached by NSGIA, and counts before and after local search (LS) for the same run.}
\label{tab:square}
\footnotesize
\setlength{\tabcolsep}{3.0pt}
\begin{tabular*}{\linewidth}{@{\extracolsep{\fill}}lrrrrrrr@{}}
\toprule
Side length $n$ & 13 & 25 & 29 & 30 & 31 & 32 & 50 \\
\midrule
OEIS A227133~\cite{oeis_sq} & 98 & 314 & 408 & 435 & 456 & 486 & --- \\
NSGIA max                   & 98 & 310 & 401 & 427 & 451 & 478 & 1005 \\
Before LS                   & 95 & 309 & 399 & 427 & 448 & 476 & 1005 \\
After LS                    & 98 & 315 & 409 & 435 & 461 & 489 & 1051 \\
\bottomrule
\end{tabular*}
\end{table}

The best Stage~2 outcome does not always originate from the densest Stage~1 state.
At $n = 32$, for example, NSGIA reached $478$ sites, whereas the bound of $489$ was obtained by running local search from a $476$-site configuration.
In the fixed-parameter series, local search improved upon the NSGIA starting configuration in $127$ out of $150$ runs, with a mean gain of $+16.47$ sites.

\subsection{Cubic lattices (\texorpdfstring{$n \le 20$}{n <= 20})}

In three dimensions, the first series reproduced all exact values of $a_3(n)$ for $n \le 8$~\cite{oeis_cb}; for $n = 7$ and $8$, local search was repeated after shifting the configuration by one lattice spacing and clearing the vacated face.
At $n = 20$, NSGIA reached $5975$ sites, while local search starting from a $5892$-site configuration lifted the lower bound to $6066$.
Across the fixed-parameter runs, local search improved the result in $44$ out of $60$ runs, adding $+33.18$ sites on average.

For $9 \le n \le 20$, the solutions were compared with the explicit construction of OEIS A269589~\cite{construction}, which marks a site whenever the bitwise logical AND of its three coordinates is zero.
That construction yields $2401$ sites at $n = 16$ and $5341$ sites at $n = 20$, whereas the hybrid method achieved $3267$ and $6066$ sites, respectively---with the $n = 16$ bound already attained under the fixed parameter set (Table~\ref{tab:cube}).

\begin{table}[t]
\centering
\caption{Marked-site counts on cubic lattices across three independent fixed-parameter runs (NSGIA output $\to$ after local search).}
\label{tab:cube}
\begin{tabular*}{\linewidth}{@{\extracolsep{\fill}}lccc@{}}
\toprule
Lattice side $n$ & Run 1 & Run 2 & Run 3 \\
\midrule
10 & $821 \to 843$   & $805 \to 843$   & $809 \to 843$ \\
16 & $3131 \to 3267$ & $3132 \to 3180$ & $3133 \to 3242$ \\
20 & $5974 \to 6059$ & $5973 \to 6058$ & $5962 \to 6061$ \\
\bottomrule
\end{tabular*}
\end{table}

\subsection{Runtime scaling and \texorpdfstring{$10^6$}{10^6}-site lattices}

\begin{figure}[t]
\centering
\includegraphics[width=\linewidth]{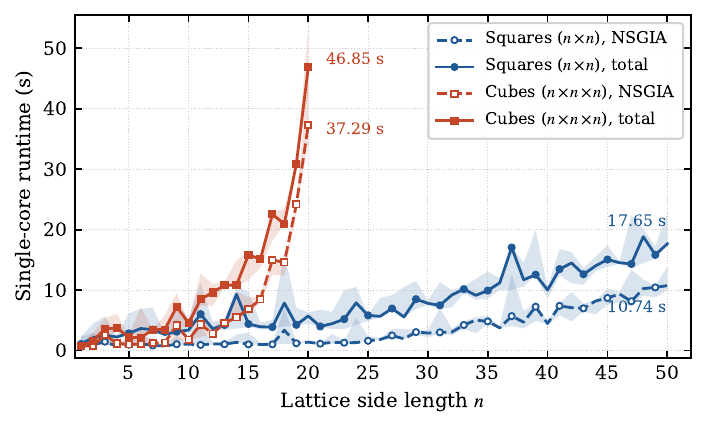}
\caption{Single-core runtime versus lattice side length $n$ at fixed parameters. Dashed curves correspond to Stage~1 (NSGIA) and solid curves to the full two-stage method; markers indicate medians over three independent runs, and shaded bands span the $[t_{\min}, t_{\max}]$ range.}
\label{fig:runtime}
\end{figure}

Figure~\ref{fig:runtime} shows the single-core runtime scaling across the fixed-parameter benchmark.
Median runtimes for Stage~1 and the full two-stage pipeline reached $10.74\;\text{s}$ and $17.65\;\text{s}$ on the $50^2$ lattice, and $37.29\;\text{s}$ and $46.85\;\text{s}$ on the $20^3$ lattice.
Stage~1 timings include Hamiltonian construction and feasible-configuration tracking, but exclude prior parameter tuning.

To test scalability on $10^6$-site instances, control runs were carried out with NSGIA parallelized across six cores and local search on a single core.
On the $1000^2$ lattice, $1000$ NSGIA steps marked $164\,363$ sites, and $10^6$ local-search moves raised the count to $176\,637$.
On the $100^3$ lattice, $2000$ NSGIA steps produced $602\,633$ sites, and $15\;\text{s}$ of local search (restricted to single-site additions and single-site swaps) increased the total to $611\,304$.

At an equal number of local-search moves in two dimensions and an equal number of site selections in three dimensions, initializing local search from the NSGIA configuration outperformed starting from an empty lattice by $2242$ and $3711$ sites, respectively.
At comparable total CPU wall-clock times ($139\;\text{s}$ and $145\;\text{s}$), however, empty-lattice local search reached $178\,275$ and $611\,505$ sites.
Because only a single run was performed per size under differing compilation settings and CPU loads, this large-scale comparison remains preliminary.

\section{Conclusion}

Encoding geometric exclusion constraints directly as fourth- and eighth-order many-body spin interactions enables NSGIA to operate on the original $n^D$ variables without quadratization or auxiliary spins.
Pairing spin-amplitude dynamics with local search consistently improves solution density: in the fixed-parameter benchmark, local search improved on the Stage~1 output in $171$ of $210$ runs, gaining $+16.47$ sites on average for squares and $+33.18$ for cubes.
On $10^6$-site lattices, starting local search from an NSGIA state yielded an advantage at fixed move budgets, though no net advantage was observed at equal total CPU wall-clock time.

The hybrid method improves the lower bounds on $a_2(n)$ for $n = 25, 29, 31$, and $32$ to $315, 409, 461$, and $489$ sites, respectively, and produces verified feasible configurations up to $50^2$ ($1051$ sites) and $20^3$ ($6066$ sites).
More detailed tables of the obtained bounds and configurations are posted in the open OEIS entries A227133 and A268239~\cite{oeis_sq,oeis_cb}.
These results illustrate the practical utility of hybrid quantum-classical solvers for lattice spin models with long-range higher-order couplings and related combinatorial optimization problems.

\begin{acknowledgments}
The authors thank Evgeniy~O.~Kiktenko (Head of the Quantum Information Technologies group at the Russian Quantum Center) for helpful discussions and valuable comments.
\end{acknowledgments}

\bibliographystyle{unsrturl}
\bibliography{references}

\end{document}